\documentclass[a4paper,11pt]{article}

\usepackage[margin=1in]{geometry}
\usepackage{authblk}
\usepackage[
    backend=biber,
    style=alphabetic,
    sorting=nyt,
    sortcites=true,
    giveninits=true
]{biblatex}
\usepackage[T1]{fontenc}
\usepackage{mathtools, amssymb, amsthm, physics, graphicx, placeins, mleftright, color}
\usepackage{colortbl}
\usepackage[ruled,vlined,linesnumbered]{algorithm2e}
\usepackage[dvipsnames]{xcolor}
\usepackage{todonotes}
\usepackage{float}

\usepackage{hyperref}
\hypersetup{
    colorlinks = true,
    linkcolor  = blue,
    citecolor  = green!60!black,
    urlcolor   = blue
}

\usepackage{cleveref}
\makeatletter
\@ifundefined{RemoveFromHook}{}{%
    \RemoveFromHook{label}[firstaid/cleveref]%
}
\makeatother

\theoremstyle{plain}

\newtheorem{theorem}{Theorem}[section]
\newtheorem{proposition}[theorem]{Proposition}
\newtheorem{lemma}[theorem]{Lemma}

\theoremstyle{definition}

\theoremstyle{remark}

\newcommand{\bits}{\{0,1\}}
\newcommand{\Ot}{\widetilde O}

\author{
  Stephen Alstrup\thanks{\texttt{s.alstrup@di.ku.dk}, \href{https://orcid.org/0000-0001-7896-8386}{ORCID 0000-0001-7896-8386}}
  \ and
  Mads Vestergaard Jensen\thanks{\texttt{mvje@di.ku.dk}, \href{https://orcid.org/0009-0007-0929-5924}{ORCID 0009-0007-0929-5924}}
}

\affil{BARC, University of Copenhagen\thanks{The authors are part of BARC, Basic Algorithms Research Copenhagen, supported by the VILLUM Foundation grant 54451.}}

\title{Near-Optimal Distance Labeling for Unweighted Planar Graphs}
\date{}

\begin{document}

\maketitle
\begin{abstract}
We show that every unweighted undirected planar graph on $n$ vertices admits exact distance labels of $\Ot(n^{1/3})$ bits per vertex.
A fixed decoder recovers the distance between any two vertices from their labels alone.
This matches the $\Omega(n^{1/3})$ lower bound of Gavoille, Peleg, P\'erennes and Raz up to polylogarithmic factors.
The main ingredient is a labelling theorem for binary words.
It allows us to minimise the sum of two distance sequences along a separator path of length $d$ using $\Ot(\sqrt d)$ bits per query vertex.
\end{abstract}
{
  \hypersetup{linkcolor=black}
}

\section{Introduction}

A distance labelling scheme assigns a binary string to each vertex of a graph so that a fixed decoder can recover the exact distance between any two vertices from their labels alone.
How short can we make the longest label in an unweighted, undirected planar graph on $n$ vertices?

Gavoille, Peleg, P\'erennes and Raz~\cite{GPPR} proved a lower bound of $\Omega(n^{1/3})$ bits and an upper bound of $O(\sqrt n\log n)$ bits.
Gawrychowski and Uzna\'nski~\cite{GU} improved the upper bound to $O(\sqrt n)$ bits.
Rotbart and Weimann~\cite{RW} obtained $\widetilde O(n^{1/3})$ bits per vertex for queries on a single designated face, where $\widetilde O$ hides polylogarithmic factors.

We show that $O(n^{1/3}\log^{12}(n+2))$ bits per vertex suffice for \emph{all} vertex pairs, matching the lower bound up to polylogarithmic factors.

\paragraph{Proof overview.}
We use cycle separators whose vertices are covered by two shortest paths.
If $S$ separates $u$ and $v$, then $d(u,v)=\min_{p\in S}\{d(u,p)+d(v,p)\}$.
Our labels let the decoder compute this minimum without recovering the two lists of distances to $S$.
In Section~\ref{sec:scheme}, we encode distance changes along a separator path by a binary word.
For a fixed path and side of the cycle, planarity ensures that the coordinatewise difference of any two such words changes sign at most twice after zeros are removed.
In Section~\ref{sec:main}, we show that this property lets us compute the minimum using $\widetilde O(\sqrt d)$ bits per word of length $d$.
We limit the word length to $b$ by storing distances to $O(n/b)$ vertices in selected layers of a breadth-first search.
This gives $\widetilde O(n/b+\sqrt b)$ bits per label, which is $\widetilde O(n^{1/3})$ for $b=\lceil n^{2/3}\rceil$.

\paragraph{Related work.}
Abboud, Gawrychowski, Mozes and Weimann~\cite{AGMW} showed that the pairwise distances among $k$ designated vertices of an unweighted planar graph on $n$ vertices admit a joint encoding of $\widetilde O(\min\{k^2,\sqrt{kn}\})$ bits.
In a labelling scheme, the decoder has access only to the labels of the two query vertices.

Fix $k$ consecutive vertices $p_1,\ldots,p_k$ on the boundary of a face.
Li and Parter~\cite{LP} showed that as $v$ ranges over the vertices of the graph, there are only $O(k^3)$ distinct sequences of distance increments $(d(v,p_{i+1})-d(v,p_i))_{i=1}^{k-1}$.
Fredslund-Hansen, Mozes and Weimann~\cite{FMW} obtained the tight bound of $O(k^2)$.

\paragraph{Further results.}
In ongoing work, we have obtained an exact distance labelling scheme with $O(n^{1/3})$ bits per label, deterministic construction time $\widetilde O(n^{4/3})$ and fast decoding time.
These bounds hold simultaneously for simple unweighted planar graphs given by adjacency lists on a word RAM with $\Theta(\log(n+2))$-bit words.

We have also obtained a scheme using $O(\varepsilon^{-1/2}\log(2n)\log^{11}(2/\varepsilon))$ bits per label with stretch $1+\varepsilon$ for every $0<\varepsilon\leq 1$.
Let $\mu=\min\{n^{1/3},\varepsilon^{-1/2}\}$.
By combining a variant of the grid construction of Gavoille et al.~\cite{GPPR} with the lower bound for trees of Freedman et al.~\cite{FGNW}, we show that any scheme of stretch at most $1+\varepsilon$ requires $\Omega(\mu+\log n\log(2\mu))$ bits per label in the worst case.
We plan to include the proofs of these further results in a revised version.

\section{The labelling scheme}\label{sec:scheme}
In this section, we prove the main theorem of this work.

\begin{theorem}\label{thm:planar}
There is a fixed decoder $D_{\mathrm{dist}}$ such that every unweighted undirected planar graph $G$ on $n$ vertices admits a labelling $\lambda\colon V(G)\to\bits^*$ with $D_{\mathrm{dist}}(\lambda(u),\lambda(v))=d_G(u,v)$ for all $u,v\in V(G)$.
Every label satisfies $|\lambda(v)|\leq O(n^{1/3}\log^{12}(n+2))$.
\end{theorem}

The main idea is to find a cycle separating the two query vertices $u$ and $v$.
Since every path from $u$ to $v$ must intersect the cycle, it suffices to minimise $d_G(u,p)+d_G(v,p)$ over all vertices $p$ on the cycle.
The difficulty is that the cycle may contain $\Theta(n)$ vertices, making it too expensive to store all these distances explicitly.

We will choose cycles consisting of two shortest paths and an edge joining their endpoints.
This allows us to reduce the problem of storing distances to the cycle to a labelling problem on binary words.

\paragraph{Subdividing the edges.}
Consider the distances from a vertex $z$ to the vertices of a path.
Since consecutive vertices are adjacent, their distances from $z$ differ by at most one.
We would like these distances to differ by exactly one, so that each step along the path can be represented by a single bit indicating whether the distance increases or decreases.

To achieve this, consider a connected component of $G$ with at least two vertices.
Discard loops and redundant parallel edges, fix a plane embedding and subdivide every edge once to obtain a graph $H$.
Write $N=|V(H)|$ and call the vertices of $G$ \emph{original}.
By planarity, $N=O(n)$.

Every edge of $H$ joins an original vertex to a subdivision vertex, so $H$ is bipartite.
Consequently, the distances from any fixed vertex to two adjacent vertices have opposite parity and therefore differ by exactly one.

Finally, for any two original vertices $u,v$, we have $d_H(u,v)=2d_G(u,v)$.
Thus it suffices to construct a distance labelling scheme for $H$.

\subsection{Distances across a cycle}

Let $C$ be a simple cycle consisting of two shortest paths $P_1,P_2$ in $H$ with a common endpoint and an edge joining their other endpoints.
We call the two paths the \emph{branches} of $C$ and allow one of them to consist of a single vertex.
The closing edge may be an auxiliary edge drawn inside a face of $H$.
Distances are always measured using edges of $H$ alone.

View the embedding on the sphere and let $H_L,H_R$ consist of the vertices and edges of $H$ in the two closed disks bounded by $C$.
Both graphs contain both branches and are connected.
Indeed, a vertex inside a disk can reach the boundary by following a path in $H$ until it first meets $C$, and the branches connect all vertices of $C$.

A shortest path may cross $C$ several times.
The next lemma shows that we can recover its length by joining two paths at a single vertex of $C$.

\begin{lemma}\label{lem:meeting}
Let $u\in V(H_L)$ and $v\in V(H_R)$.
Every shortest $u$--$v$ path in $H$ contains a vertex $p$ of $C$ such that
\[
 d_H(u,v)=d_{H_L}(u,p)+d_{H_R}(v,p).
\]
\end{lemma}

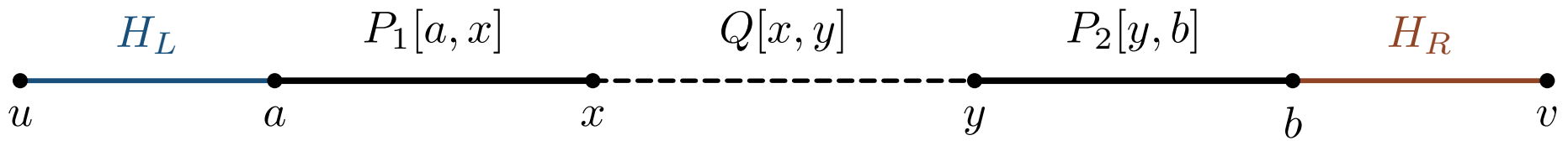
\begin{figure}[!ht]
\centering
\begin{tikzpicture}[x=1cm,y=1cm,font=\small,line cap=round]
\definecolor{leftdisk}{HTML}{18507B}
\definecolor{rightdisk}{HTML}{904426}
\draw[line width=1.1pt,leftdisk] (0,0)--(2,0);
\draw[line width=1.45pt] (2,0)--(4.5,0);
\draw[line width=1pt,densely dashed] (4.5,0)--(7.5,0);
\draw[line width=1.45pt] (7.5,0)--(10,0);
\draw[line width=1.1pt,rightdisk] (10,0)--(12,0);
\foreach \x/\n in {0/u,2/a,4.5/x,7.5/y,10/b,12/v}
  \fill (\x,0) circle(1.7pt) node[below=2pt] {$\n$};
\node[leftdisk,above] at (1,.08) {$H_L$};
\node[above] at (3.25,.08) {$P_1[a,x]$};
\node[above] at (6,.08) {$Q[x,y]$};
\node[above] at (8.75,.08) {$P_2[y,b]$};
\node[rightdisk,above] at (11,.08) {$H_R$};
\end{tikzpicture}
\caption{The modified shortest path when $a$ and $b$ lie on different branches.
Both solid middle segments lie on the cycle and belong to both disks.
The disk containing the dashed segment determines whether the two paths meet at $x$ or at $y$.}
\label{fig:meeting}
\end{figure}

\begin{proof}
A shortest $u$--$v$ path $Q$ must meet $C$, possibly at $u$ or $v$.
Let $a$ and $b$ be its first and last vertices on $C$.
The part of $Q$ up to $a$ lies in $H_L$, and the part from $b$ onwards lies in $H_R$.
Whenever $x,y$ on $Q$ lie on the same branch, we may replace the subpath $Q[x,y]$ from $x$ to $y$ by the corresponding subpath of the branch, since both are shortest paths.

If $a$ and $b$ lie on the same branch, make this replacement and take $p=a$.
Otherwise, suppose $a\in P_1$ and $b\in P_2$, exchanging the branches if necessary.
Let $y$ be the first vertex of $Q$ on $P_2$ and let $x$ be the last vertex of $Q$ on $C$ before $y$.
Then $x\in P_1$.
Replace $Q[a,x]$ and $Q[y,b]$ by the corresponding subpaths of $P_1$ and $P_2$, respectively.
The remaining subpath $Q[x,y]$ has no internal vertex on $C$, so it lies in one disk, as illustrated in Figure~\ref{fig:meeting}.
Take $p=y$ if $Q[x,y]$ lies in $H_L$, and $p=x$ otherwise.

In each case $p$ lies on $Q$ and the new path is shortest, with its prefix to $p$ in $H_L$ and its suffix from $p$ in $H_R$.
\end{proof}

\subsection{From distances to binary words}\label{sec:disk}

For $u\in V(H_L)$, $v\in V(H_R)$ and a subpath $P=(p_0,\ldots,p_d)$ of either branch, define
\[
 \delta_P(u,v)=\min_{0\leq t\leq d}\bigl(d_{H_L}(u,p_t)+d_{H_R}(v,p_t)\bigr).
\]
Every term is the length of a walk from $u$ to $v$ in $H$.
Thus Lemma~\ref{lem:meeting} gives $d_H(u,v)=\min\{\delta_{P_1}(u,v),\delta_{P_2}(u,v)\}$.
We will compute $\delta_P(u,v)$ from a single distance and a word label at each vertex.

Fix $P$ and consider one side $K\in\{H_L,H_R\}$.
For $z\in V(K)$, the distances from $z$ to $p_{i-1}$ and $p_i$ in $K$ differ by at most one since these vertices are adjacent.
Since $K$ is bipartite, every step changes colour, so the two distances have opposite parity.
Thus they differ by exactly one.
Define the word $x_z$ of length $d$ by setting $x_z[i]=1$ if the distance increases and $x_z[i]=0$ if it decreases.
Writing $S_x(t)=\sum_{i=1}^t x[i]$, we have
\[
 d_K(z,p_t)=d_K(z,p_0)+2S_{x_z}(t)-t,
\]
since the first $t$ steps consist of $S_{x_z}(t)$ increases and $t-S_{x_z}(t)$ decreases.

Let $X$ and $Y$ be the sets of words obtained in $H_L$ and $H_R$, respectively, using the same order of $P$ on both sides.
For the word $x$ of $u$ in $H_L$ and the word $y$ of $v$ in $H_R$, substituting the two distance formulas gives
\[
 \delta_P(u,v)=d_{H_L}(u,p_0)+d_{H_R}(v,p_0)
     +2\underbrace{\min_{0\leq t\leq d}\bigl(S_x(t)+S_y(t)-t\bigr)}_{J(x,y)}.
\]
It remains to compute $J(x,y)$ from short labels assigned to $x$ and $y$.
The following theorem, which we prove in Section~\ref{sec:main}, allows us to do so under a restriction on the two families $X$ and $Y$.

For two binary words $x,x'$ of length $d$, let $\sigma(x,x')$ denote the number of sign changes in the sequence $(x[k]-x'[k])_{k=1}^d$ after deleting all zeros.
A family or list of words is \emph{admissible} if $\sigma(x,x')\leq 2$ for every pair of its words.

\begin{theorem}\label{thm:words}
There is a fixed decoder $D\colon\bits^*\times\bits^*\to\mathbb Z$ with the following property.
For every $d\geq1$ and all admissible $X,Y\subseteq\bits^d$, there exist maps $\lambda_L\colon X\to\bits^*$ and $\lambda_R\colon Y\to\bits^*$ such that
\[
 D(\lambda_L(x),\lambda_R(y))=J(x,y)
 \qquad\text{for all }(x,y)\in X\times Y.
\]
Every label $\lambda\in\lambda_L(X)\cup\lambda_R(Y)$ satisfies $|\lambda|\leq O(\sqrt d\log^{11}(d+2))$.
\end{theorem}

To apply Theorem~\ref{thm:words}, it remains to show that both $X$ and $Y$ are admissible.
This is where we use planarity.

\begin{lemma}\label{lem:disk-words}
For $z,z'\in V(K)$, the sequence $(x_z[i]-x_{z'}[i])_{i=1}^d$ changes sign at most twice after zeros are deleted.
\end{lemma}

\begin{proof}
For $q\in V(K)$ put $f(q)=d_K(z,q)-d_K(z',q)$.
Along a shortest path towards $z$, the first distance decreases by one at each step and the second decreases by at most one.
Hence $f$ never increases.
Similarly, $f$ never decreases along a shortest path towards $z'$.

Choose vertices $a,b$ minimising and maximising $f$ on $C$, respectively.
If $f$ is constant on $C$, the two words are equal.
Otherwise, we claim that $f$ is nondecreasing along each of the two arcs of $C$ from $a$ to $b$.
Suppose $f$ decreases from $s$ to $t$ on such an arc.
Then $f(a)\leq f(t)<f(s)\leq f(b)$, so $s\neq a$ and $t\neq b$.
Thus $a,s,t,b$ are four distinct vertices in this order on $C$.
The union of shortest paths from $a$ and $t$ to $z$ contains an $a$--$t$ path on which $f\leq f(t)$.
Likewise, the union of shortest paths from $s$ and $b$ to $z'$ contains an $s$--$b$ path on which $f\geq f(s)$.
Since $f(t)<f(s)$, these two paths are disjoint.
This contradicts the Jordan curve theorem, as their endpoints alternate on the boundary of the disk.

Thus, in cyclic order around $C$, the direction of change of $f$ can switch only at $a$ and $b$.
Along $P$ we have $f(p_i)-f(p_{i-1})=2(x_z[i]-x_{z'}[i])$, proving the claim.
\end{proof}

Thus $X$ and $Y$ are admissible, so for $d\geq 1$ we can apply Theorem~\ref{thm:words} to $(X,Y)$.
The vertices $u$ and $v$ store, respectively,
\[
 \bigl(d_{H_L}(u,p_0),\lambda_L(x)\bigr)
 \qquad\text{and}\qquad
 \bigl(d_{H_R}(v,p_0),\lambda_R(y)\bigr).
\]
The word decoder $D$ recovers $J(x,y)$ from $\lambda_L(x)$ and $\lambda_R(y)$.
Adding twice this value to the two stored distances gives $\delta_P(u,v)$.
Each word label takes $O(\sqrt d\log^{11}(d+2))$ bits.
If $P$ consists of a single vertex, the two distances alone suffice.

\subsection{Choosing the cycle}

We use the shortest-path separator technique of Lipton and Tarjan~\cite{LT} and Thorup~\cite{Tho}.
Fix a breadth-first search tree $T$ of $H$.
Each vertex will need information about only $O(\log N)$ cycles.

Extend $H$ to a simple triangulation $\widehat H$ by adding edges inside faces without adding vertices.
Such an extension exists by taking a maximal simple plane supergraph on the same vertex set.
Indeed, a cut vertex would allow us to join two consecutive neighbours in different components after its deletion.
Thus every face boundary is a cycle.
On a face of length at least four, at least one of the two diagonals between four consecutive vertices is missing, since both cannot be drawn outside the face without crossing.

\begin{lemma}\label{lem:cycle-tree}
There is a binary tree of height $O(\log N)$ with a distinct leaf for each original vertex.
Each internal node has a cycle separator $C$ whose branches are paths in $T$ from an ancestor to a descendant.
The vertices assigned to leaves in the left and right subtrees belong to $H_L$ and $H_R$, respectively.
\end{lemma}

\begin{proof}
Place a dual vertex in each face of $\widehat H$.
For each edge $e=ab$ of $\widehat H$ outside $T$, draw an edge $e^*$ between its incident faces crossing only $e$.
These dual edges form a tree $T^*$.
Indeed, the tree path from $a$ to $b$ together with $e$ forms a simple cycle $C_e$.
Among the chosen dual edges only $e^*$ crosses $C_e$, so deleting $e^*$ disconnects its endpoints.
Thus the chosen edges form a forest.
If $\widehat H$ has $f$ faces, then $|E(T^*)|=|E(\widehat H)|-(N-1)=f-1$ by Euler's formula, so $T^*$ is a tree.
The two components of $T^*-e^*$ therefore consist of the faces on the two sides of $C_e$.
If $w$ is the lowest common ancestor of $a$ and $b$, the two branches of $C_e$ are the tree paths from $w$ to $a$ and $b$.
Both are shortest paths in $H$ since they are subpaths of shortest paths from the root.

Assign each original vertex an incident face of $\widehat H$ as follows.
Choose an incident edge of $H$, direct it towards its subdivision vertex and take the face on its left.
These faces are distinct.
Indeed, any two edges of a triangle are consecutive in its cyclic order, whereas two edges directed from original to subdivision vertices cannot be consecutive in a directed traversal of its boundary.

To build the binary tree, recursively split $T^*$ by deleting an edge until each part is a single face.
For a subtree with $k\geq 2$ faces choose an edge maximising the size $s$ of the smaller part.
Its endpoint in the larger part has at most two other neighbours, since each face is a triangle.
Each of the corresponding subtrees has at most $s$ faces, since cutting off a larger one would leave more than $s$ faces on both sides.
Thus the larger part has at most $1+2s\leq 3s$ faces, and hence at most $3k/4$.
Since $f=2N-4$, this gives height $O(\log N)$.

At a split along $e^*$, order the two parts as left and right and use the full cycle $C_e$ in the original embedding.
The parts lie in different components of $T^*-e^*$.
Each original vertex belongs to the closed disk containing its assigned face, even if the vertex lies on $C_e$.
\end{proof}

\subsection{Restricting the length of the words}

Even a single branch can have $\Theta(N)$ vertices, in which case Theorem~\ref{thm:words} only gives a bound of $O(\sqrt N\log^{11}(N+2))$ bits.
To shorten the words, we store distances to a small set of vertices separately.
Layer $i$ consists of the vertices of $H$ at distance $i$ from the root of $T$.
Fix an integer $b\geq 2$.
Among the $b$ residue classes of layer indices modulo $b$, choose one whose layers contain the fewest vertices in total.
Let $M$ be the union of these layers, so $|M|\leq N/b$.
We \emph{mark} every vertex of $M$.
A \emph{band} is a maximal sequence of consecutive unmarked layers.

\begin{lemma}\label{lem:short-branches}
Every path avoiding $M$ lies in a single band.
The intersection of a separator branch with a band is either empty or a subpath of length less than $b$.
\end{lemma}

\begin{proof}
The layer indices of adjacent vertices differ by at most one, so a path cannot skip a marked layer.
Along a branch, the layer index increases by one at each step away from the root.
The claim follows since a band contains at most $b-1$ layers.
\end{proof}

\subsection{The labels and the decoder}

If a shortest path meets $M$, it suffices to know the distances from both endpoints to all marked vertices.
Otherwise, Lemma~\ref{lem:short-branches} allows us to restrict the meeting vertex to the band of the endpoints.
We still measure distances in the entire graphs $H_L$ and $H_R$.

\begin{proof}[Proof of Theorem~\ref{thm:planar} assuming Theorem~\ref{thm:words}]
Ignoring logarithmic factors, the distances to marked vertices cost $O(N/b)$ bits per vertex and the word labels cost $O(\sqrt b)$ bits.
We balance the two terms by taking $b=\lceil N^{2/3}\rceil$.

\emph{Information stored once per vertex.}
Each original vertex stores its identifier and that of its connected component.
An isolated vertex needs nothing else.
In each larger component, fix an order $q_1,\ldots,q_m$ of the marked vertices.
Each original vertex $z$ stores $m$ and the distances $d_H(z,q_1),\ldots,d_H(z,q_m)$ in this order.
It also stores a bit indicating whether it is marked and, if unmarked, the index of its band.

\emph{Information stored at each split.}
An unmarked vertex $z$ follows the path from the root of the binary tree in Lemma~\ref{lem:cycle-tree} to its assigned leaf.
At each split on this path it stores one bit indicating whether it goes left or right.
This bit determines which of $H_L,H_R$ supplies its distances, even when $z$ lies on the cycle.

Intersect $P_1$ and $P_2$ with the band of $z$ and store the following information for each intersection, in this order.
Use two bits to indicate whether the intersection is empty, a single vertex or a path of positive length.
For a nonempty intersection $P=(p_0,\ldots,p_d)$, read in increasing order of layer index, $z$ stores its distance to $p_0$ on its side.
If $d\geq 1$, it also stores the word label for $P$ on that side.
For a given split, band and branch with $d\geq1$, a single application of Theorem~\ref{thm:words} supplies the maps $\lambda_L,\lambda_R$ for all vertices concerned.

\emph{Decoding.}
The identifiers determine whether to return zero for equal vertices or infinity for vertices in different components.
For distinct vertices $u,v$ in the same component, first compute
\[
 \min_{1\leq i\leq m}\bigl(d_H(u,q_i)+d_H(v,q_i)\bigr),
\]
taking an empty minimum to be infinity.

If $u,v$ are both unmarked and in the same band, compare their sequences of left and right choices.
Since their leaves are distinct, there is a first position where the two bits differ.
The preceding bits agree, so both labels describe the same cycle at this position.
The common band determines the same intersection for both vertices on each branch.
Put the vertex going left first and compute $\delta_P(u,v)$ for each nonempty subpath $P$ using the two stored distances and, when present, the two word labels.
In all cases the decoder takes the smallest candidate, including the minimum through marked vertices, and divides it by two.

\emph{Correctness.}
Every finite candidate is the length of a walk in $H$.
Fix a shortest $u$--$v$ path in $H$.
If it contains a marked vertex, the minimum through $M$ equals $d_H(u,v)$.
Otherwise the entire path lies in the common band of $u,v$ by Lemma~\ref{lem:short-branches}.
By Lemma~\ref{lem:meeting} it contains a vertex $p$ of the separating cycle at which the two disk distances sum to $d_H(u,v)$.
Since $p$ lies in this band, one of the two intersections contains $p$ and gives the exact distance.
Dividing by two therefore gives $d_G(u,v)$.

\emph{Label length.}
The distances to marked vertices take $O((N/b)\log(N+2))$ bits.
Each of the $O(\log N)$ splits contributes at most two word labels of $O(\sqrt b\log^{11}(b+2))$ bits each, by Lemma~\ref{lem:short-branches} and Theorem~\ref{thm:words}.
We store the number of splits and prefix each word label by its length.
Using self-delimiting binary encodings, the two identifiers take $O(\log(n+2))$ bits and each remaining integer takes $O(\log(N+2))$ bits.
Including identifiers and delimiters, every label satisfies
\[
 |\lambda(z)|\leq O\bigl(\log(n+2)+(N/b)\log(N+2)+\sqrt b\log^{12}(N+2)\bigr)
 =O(n^{1/3}\log^{12}(n+2)).
 \qedhere
\]
\end{proof}

\newcommand{\tables}{\mathcal T}

\section{The word labeling compression}\label{sec:main}
In this section, we prove Theorem~\ref{thm:words}.
Recall that for a binary word $x$ of length $d$, we write $S_x(t)=\sum_{k=1}^t x[k]$ for the number of ones among its first $t$ positions.
Our goal is to compute
\[
 J(x,y)=\min_{0\leq t\leq d}\bigl(S_x(t)+S_y(t)-t\bigr)
\]
from short labels assigned to $x$ and $y$.

We first allow repeated words and bound the total size of a representation of all answers.
An \emph{instance} consists of two lists $A=(A_1,\ldots,A_a)$ and $B=(B_1,\ldots,B_b)$ of length-$d$ words.
A \emph{representation} of $(A,B)$ assigns to each occurrence $A_i$ a function $f_i\colon K_i\to\mathbb Z$ and to each occurrence $B_j$ a function $g_j\colon L_j\to\mathbb Z$.
The sets $K_i$ and $L_j$ are finite sets of integer keys, and all function values lie in $[-d,d]$.
For every $i,j$ we require $K_i\cap L_j\ne\varnothing$ and
\begin{equation}\label{eq:rep}
 J(A_i,B_j)=\min_{k\in K_i\cap L_j}\bigl(f_i(k)+g_j(k)\bigr).
\end{equation}
The \emph{size} of a representation is the total number of key--value pairs, $\sum_i\abs{K_i}+\sum_j\abs{L_j}$.
A representation naturally induces a labeling scheme.
The label of $A_i$ consists of the pairs $(k,f_i(k))$ for $k\in K_i$, and the label of $B_j$ consists of the pairs $(k,g_j(k))$ for $k\in L_j$.
Given two labels, the decoder computes $J(A_i,B_j)$ using~\eqref{eq:rep}.
For example, taking all prefix lengths as keys gives the labels
\[
 \lambda_L(A_i)=\{(t,S_{A_i}(t)):0\leq t\leq d\},
 \qquad
 \lambda_R(B_j)=\{(t,S_{B_j}(t)-t):0\leq t\leq d\}.
\]
By the definition of $J$, this gives a representation of total size $(a+b)(d+1)$.
Since each key and value can be encoded in $O(\log(d+2))$ bits, each label requires $O(d\log(d+2))$ bits, for a total of $O((a+b)d\log(d+2))$ bits.

We shall prove the following improved bound for instances with $a=b=m$.

\begin{proposition}\label{prop:total}
Let $d,m\geq1$ and let $A,B$ be admissible lists of $m$ words each, all of length $d$.
Then $(A,B)$ admits a representation of size $O(m\sqrt{d}\log^9(2dm))$.
\end{proposition}

We first deduce Theorem~\ref{thm:words} from Proposition~\ref{prop:total}.
To apply Proposition~\ref{prop:total}, we need a bound on the number of distinct words in an admissible list.
We will also use this bound to handle instances in which one list is much larger than the other.

\begin{lemma}\label{lem:family}
An admissible list of length-$d$ words contains at most $\sum_{k=0}^3\binom{d}{k}$ distinct words.
\end{lemma}

\begin{proof}
For $r\in\{0,1,2\}$ let $N_r(d)$ be the largest size of a set of length-$d$ words with at most $r$ sign changes per pair.
Clearly $N_r(0)=1$.
If $r=0$, the words are totally ordered coordinatewise.
Distinct words then have different numbers of ones, so $N_0(d)\leq d+1$.

For $r,d\geq1$, delete the last bit of every word.
There are at most $N_r(d-1)$ distinct prefixes.
Only prefixes admitting both final bits contribute a second word.
Any two such prefixes have at most $r-1$ sign changes.
Indeed, if they had $r$ sign changes, we could choose final bits whose difference has the opposite sign to the last nonzero difference, producing $r+1$ sign changes.
Thus $N_r(d)\leq N_r(d-1)+N_{r-1}(d-1)$.
Pascal's identity gives $N_r(d)\leq\sum_{k=0}^{r+1}\binom{d}{k}$ by induction.
Taking $r=2$ proves the lemma.
\end{proof}

\begin{lemma}\label{lem:half}
Assume Proposition~\ref{prop:total}.
For every $E\subseteq X\times Y$, there exist subsets $X'\subseteq X$ and $Y'\subseteq Y$ satisfying $\abs{E\cap(X'\times Y')}\geq\frac{\abs{E}}{2}$.
Moreover, letting $A$ and $B$ be lists containing each word of $X'$ and $Y'$ exactly once, respectively, there exists a representation of $(A,B)$ satisfying
\[
 \abs{K_i},\abs{L_j} = O(\sqrt{d}\log^9(d+2))
 \qquad\text{for all }i,j
\]
\end{lemma}

\begin{proof}
Suppose $E$ is nonempty and enumerate its $m$ pairs as $(x_1,y_1),\ldots,(x_m,y_m)$.
Construct the lists $A=(x_1,\ldots,x_m)$ and $B=(y_1,\ldots,y_m)$.

By Proposition~\ref{prop:total}, $(A,B)$ admits a representation of total size $N=O(m\sqrt{d}\log^9(2dm))$.
Since $m\leq\abs{X}\abs{Y}=O(d^6)$ by Lemma~\ref{lem:family}, we have $N/m=O(\sqrt{d}\log^9(d+2))$.

Discard $f_i$ whenever $\abs{K_i}>2N/m$ and discard $g_j$ whenever $\abs{L_j}>2N/m$.
Since $\sum_{i=1}^m(\abs{K_i}+\abs{L_i})=N$, at most $m/2$ functions are discarded.
Consequently, there are at least $m/2$ indices $i$ for which neither $f_i$ nor $g_i$ is discarded.

Let $X'$ consist of the words in $A$ having at least one remaining function, and define $Y'$ analogously.
Every index $i$ retaining both functions satisfies $(x_i,y_i)\in X'\times Y'$.
Hence $\abs{E\cap(X'\times Y')}\geq m/2$.
Finally, choose one remaining function for each word in $X'$ and $Y'$.
These functions form a representation of $(X',Y')$, since~\eqref{eq:rep} holds for every pair of occurrences, regardless of which occurrences we choose.
\end{proof}

\begin{proof}[Proof of 
Theorem~\ref{thm:words}]
Initially, let $E=X\times Y$ and assign an empty label to every word in $X$ and $Y$.
In iteration $t$, apply Lemma~\ref{lem:half} to obtain subsets $X'$ and $Y'$ and a representation of the corresponding lists $A$ and $B$.
For each $A_i=x$, append the triples $(t,k,f_i(k))$ for all $k\in K_i$ to $\lambda_L(x)$.
Similarly, for each $B_j=y$, append the triples $(t,k,g_j(k))$ for all $k\in L_j$ to $\lambda_R(y)$.
Finally, set $E\gets E\setminus(X'\times Y')$.
We repeat this procedure until $E=\varnothing$.
Since each iteration removes at least half the pairs in $E$, and initially $\abs{E}=O(d^6)$, this takes $O(\log(d+2))$ iterations.

\emph{Decoding.}
Given $\lambda_L(x)$ and $\lambda_R(y)$, the decoder returns
\[
 \min\{u+v \mid (t,k,u)\in\lambda_L(x),\ (t,k,v)\in\lambda_R(y)\}.
\]
Thus two entries are considered together only if they have the same iteration number $t$ and the same key $k$.

\emph{Correctness.}
Fix any pair $(x,y)\in X\times Y$.
Since the procedure terminates with $E=\varnothing$, there is at least one iteration in which $x\in X'$ and $y\in Y'$.
Consider any such iteration $t$ and let $A_i=x$ and $B_j=y$.
The minimum computed by the decoder over the triples introduced in iteration $t$ is
\[
 \min_{k\in K_i\cap L_j}\bigl(f_i(k)+g_j(k)\bigr)=J(x,y),
\]
where the equality follows from~\eqref{eq:rep}.
Since this holds for every iteration containing both words, the minimum over all iterations is also $J(x,y)$.

\emph{Label size.}
By Lemma~\ref{lem:half}, each iteration adds at most $O(\sqrt{d}\log^9(d+2))$ triples to each label.
Since there are $O(\log(d+2))$ iterations, each label contains $O(\sqrt{d}\log^{10}(d+2))$ triples.

It remains to bound the number of bits required to encode a triple.
In each iteration, let $k_1<\cdots<k_q$ be the distinct keys appearing in the representation.
Whenever a function uses the key $k_r$, we store the integer $r$ in its place.
This preserves equality of keys within the iteration.
By Lemma~\ref{lem:family} and Lemma~\ref{lem:half}, the number $q$ is polynomial in $d$.
Furthermore, $t=O(\log(d+2))$ and all function values lie in $[-d,d]$.
Hence each triple can be encoded in $O(\log(d+2))$ bits using a self-delimiting binary encoding.
Consequently, every label $\lambda$ satisfies $|\lambda|=O(\sqrt{d}\log^{11}(d+2))$.

\end{proof}

\subsection{Two reductions}\label{sec:compose}

We now turn to Proposition~\ref{prop:total}.
Fix an instance $(A,B)$ of word length $d$.
We now show two reductions.

\paragraph{Splitting by position.}
Fix an integer $0\leq q\leq d$ and write each word $x$ as $x_Lx_R$ with $\abs{x_L}=q$.
Let $A_L$ and $A_R$ be the lists of left and right blocks of the words in $A$, in their original order.
Define $B_L$ and $B_R$ analogously.
Write $H_{x,y}(t)=S_x(t)+S_y(t)-t$ for the expression minimized in $J(x,y)$.

\begin{lemma}\label{lem:cut}
Representations of $(A_L,B_L)$ and $(A_R,B_R)$ of sizes $N_L$ and $N_R$ yield a representation of $(A,B)$ of size $N_L+N_R$.
For any two words $u,v$ in the same list, $\sigma(u_L,v_L)+\sigma(u_R,v_R)\leq\sigma(u,v)$.
\end{lemma}

\begin{proof}
For $t\leq q$, the prefix of length $t$ lies entirely in the left block, so $H_{x,y}(t)=H_{x_L,y_L}(t)$.

For $t\geq q$, write $t=q+u$.
The prefix of length $t$ consists of the entire left block followed by the first $u$ bits of the right block.
Hence $S_x(q+u)=S_x(q)+S_{x_R}(u)$, and similarly for $y$.
Substituting into the definition of $H$ gives
\[
 H_{x,y}(q+u)=S_x(q)+S_y(q)-q+H_{x_R,y_R}(u).
\]
Taking the minimum over both ranges gives
\begin{equation}\label{eq:cut}
 J(x,y)=\min\bigl\{J(x_L,y_L),\,S_x(q)+S_y(q)-q+J(x_R,y_R)\bigr\}.
\end{equation}
Keep the values in the left representation unchanged.
In the right representation, add $S_x(q)$ to every value assigned to $x_R$ and $S_y(q)-q$ to every value assigned to $y_R$.

For each occurrence, combine the key--value pairs of its two blocks, replacing $k$ by $2k$ on the left and $2k+1$ on the right.
The even keys give the first term of~\eqref{eq:cut} and the odd keys give the second.
Thus~\eqref{eq:rep} gives $J(x,y)$ using $N_L+N_R$ key--value pairs in total.

Finally, every sign change counted in either block is also a sign change in the full sequence of nonzero differences between $u$ and $v$.
\end{proof}

\paragraph{Splitting by comparison.}
In Lemma~\ref{lem:cut}, each occurrence of $x$ in $A$ appears in both instances, once as its prefix $x_L$ and once as its suffix $x_R$.
We now show that if every word in $A$ is comparable with a fixed pivot $p$, we can transform the words so that each occurrence in $A$ appears in only one of the two instances.

\begin{lemma}\label{lem:pivot}
Let $(A,B)$ be an instance of word length $d$ and let $p\in\bits^d$ be a pivot with $r$ zeros.
Suppose the occurrences in $A$ are partitioned into two lists $A^+$ and $A^-$ such that $x\geq p$ for every $x\in A^+$ and $x\leq p$ for every $x\in A^-$.

For each occurrence $z$ in $A$ or $B$, we can choose a word $\widehat z=\widehat z_L\widehat z_R$ with $\abs{\widehat z_L}=r$ and $\abs{\widehat z_R}=d-r$ such that the following properties hold.
\begin{enumerate}
\item If $(\widehat A^+_L,\widehat B_L)$ and $(\widehat A^-_R,\widehat B_R)$ admit representations of sizes $N_L$ and $N_R$, respectively, then $(A,B)$ admits a representation of size $N_L+N_R$.
\item For any two words $u,v$ in the same list, $\sigma(\widehat u_L,\widehat v_L)+\sigma(\widehat u_R,\widehat v_R)\leq\sigma(u,v)$.
\end{enumerate}
\end{lemma}

\begin{proof}
We construct the transformation by sorting $p$.
Whenever $(p[k],p[k+1])=(1,0)$, we exchange positions $k$ and $k+1$ in $p$ and in every word of $A$.
In every word of $B$, we sort the two bits at these positions in nonincreasing order.
Each step removes one inversion of $p$, so we eventually obtain $\widehat p=0^r1^{d-r}$.
Write $\widehat z$ for the transformed word corresponding to each occurrence $z$ in $A$ or $B$.

\emph{Preserving the minimum.}
We first show that $J(x,y)=J(\widehat x,\widehat y)$ for every $x\in A$ and $y\in B$.
Consider a single step at positions $k,k+1$, writing $x,y,p$ for the words immediately before the step.
Observe that $x$ remains comparable with $p$ throughout the procedure, since we exchange the same positions in both words.

Only $H_{x,y}(k)$ can change, since every longer prefix includes both affected positions.
For $H_{x,y}(k)$ to be strictly smaller than both neighboring values, the two successive increments must be $-1$ and $+1$.
Since $H_{x,y}(t)-H_{x,y}(t-1)=x[t]+y[t]-1$, this requires both $x$ and $y$ to have $01$ at positions $k,k+1$.

Before the step, $x$ cannot have $01$ at these positions, since it is comparable with $p$, which has $10$.
After the step, $y$ cannot have $01$ at these positions, since its two bits are sorted in nonincreasing order.
Thus we may omit $k$ when computing the minimum both before and after the step.
Since all other prefix values remain unchanged, each step preserves $J$.

\emph{Proof of (1).}
Suppose $x\in A^+$.
Since $x\geq p$, we have $\widehat x\geq\widehat p=0^r1^{d-r}$.
Thus the last $d-r$ bits of $\widehat x$ are one.
Consequently, $H_{\widehat x,\widehat y}$ is nondecreasing from $r$ onwards, so we may restrict the minimum to $t\leq r$.

Similarly, if $x\in A^-$, then $\widehat x\leq\widehat p$, so the first $r$ bits of $\widehat x$ are zero.
Consequently, $H_{\widehat x,\widehat y}$ is nonincreasing up to $r$, so we may restrict the minimum to $t\geq r$.

Applying~\eqref{eq:cut} with $q=r$ gives
\begin{equation}\label{eq:pivot}
 J(x,y)=
 \begin{cases}
 J(\widehat x_L,\widehat y_L) & \text{if }x\in A^+,\\
 S_{\widehat y}(r)-r+J(\widehat x_R,\widehat y_R) & \text{if }x\in A^-.
 \end{cases}
\end{equation}

Suppose we are given representations of $(\widehat A^+_L,\widehat B_L)$ and $(\widehat A^-_R,\widehat B_R)$ of sizes $N_L$ and $N_R$, respectively.
As in Lemma~\ref{lem:cut}, replace each key $k$ by $2k$ in the first representation and by $2k+1$ in the second.
In the second representation, add $S_{\widehat y}(r)-r$ to every value assigned to $\widehat y_R$.
Since the original values lie in $[-(d-r),d-r]$ and $-r\leq S_{\widehat y}(r)-r\leq0$, the resulting values lie in $[-d,d]$.

For each occurrence in $A$ and $B$, collect the key--value pairs assigned to its corresponding prefix and suffix wherever they appear.
Each occurrence in $A^+$ receives only even keys, and each occurrence in $A^-$ receives only odd keys.
By~\eqref{eq:pivot}, the resulting functions therefore form a representation of $(A,B)$.
Since every key--value pair is copied exactly once, its size is $N_L+N_R$.

\emph{Proof of (2).}
We first show that $\sigma(\widehat u,\widehat v)\leq\sigma(u,v)$ for any two words $u,v$ in the same list.

Consider a single step.
Since no word in $A$ has $01$ at the affected positions, exchanging the two bits sorts them in nondecreasing order.
In $B$, the two bits are sorted in nonincreasing order.

If the two affected positions of $u$ and $v$ contain equally many ones, sorting makes the two pairs of bits identical.
Otherwise, one pair is $00$ or $11$, so sorting preserves the number and sign of the nonzero differences.
In either case, the resulting sequence of nonzero signs is a subsequence of the original one.
Hence no step increases the number of sign changes.

Applying Lemma~\ref{lem:cut} to the transformed words gives
\[
 \sigma(\widehat u_L,\widehat v_L)+\sigma(\widehat u_R,\widehat v_R)
 \leq \sigma(\widehat u,\widehat v)
 \leq \sigma(u,v).
\]
\end{proof}

\subsection{Constructing the representation}\label{sec:construction}

We now construct the representation in Proposition~\ref{prop:total}.
Lemma~\ref{lem:pivot} allows us to use each occurrence in $A$ only once, provided that every word in $A$ is comparable with the pivot.
When few occurrences are incomparable with the pivot, we handle them separately and apply Lemma~\ref{lem:pivot} to the rest.
Otherwise, we use Lemma~\ref{lem:cut} to split every word in both lists at the middle position.

Write $d_0$ for the initial word length and $m$ for the initial size of each list.
In a recursive call on $(A,B)$, let $a=\abs{A}$ and $b=\abs{B}$, and let $d$ denote the current word length.
We measure progress by the product $dab$.
Splitting by comparison reduces $a$, while splitting by position reduces $d$.
Since we may exchange the roles of $a$ and $b$ before recursing, we use a measure that is invariant under this exchange.

We fix $h=6+\lceil\log_{3/2}(d_0m^2)\rceil$ and an integer $R\geq2$ throughout the construction.
The parameter $h$ bounds the depth of the recursion, while $R$ determines when we apply each reduction.
We specify the value of $R$ in Section~\ref{sec:size}.

\paragraph{When to stop.}
If either list is empty, there are no queries to answer and we discard the instance.
We call a nonempty instance \emph{active} if
\begin{equation}\label{eq:shape}
 a<d^3b\qquad\text{and}\qquad b<d^3a.
\end{equation}
All other nonempty instances are \emph{terminal}.
We can represent any terminal instance using $O(a+b)$ key--value pairs.

If $d=0$ (every word is the empty word), then $J(x,y)=0$ for every pair, so we assign $(0,0)$ to every occurrence in both lists.
For $d\geq1$, suppose first that $a\geq d^3b$.
Choose a distinct key $k_x$ for each distinct word $x$ in $A$.
Each occurrence of $x$ stores only $(k_x,0)$.
Each occurrence of $y$ in $B$ stores $(k_x,J(x,y))$ for every distinct $x$ in $A$.
For the pair $x,y$, the only key used by both occurrences is $k_x$, so~\eqref{eq:rep} gives $J(x,y)$.
By Lemma~\ref{lem:family}, there are $O(d^3)$ distinct words in $A$, giving a representation of size $a+O(d^3b)=O(a+b)$.
The case $b\geq d^3a$ is symmetric.

\paragraph{Choosing the pivot.}
We want a pivot that keeps both lists $A^+$ and $A^-$ small and leaves few occurrences incomparable with it.
For a list $A$, let $\Sigma(A)=\sum_{i=1}^{a}\sum_{j=1}^{a}\sigma(A_i,A_j)$,
Since $A$ is admissible, $\Sigma(A)\leq2a^2$.

\begin{lemma}\label{lem:median}
For every nonempty list $A$, we can choose an occurrence $p$ in $A$ incomparable with at most $h\Sigma(A)/a$ occurrences.
After removing these occurrences and the chosen occurrence of $p$, the remaining list admits a partition $A^+,A^-$ as in Lemma~\ref{lem:pivot} with $\abs{A^+},\abs{A^-}\leq(1/2+1/h)a$.
\end{lemma}

\begin{proof}
Order the occurrences in $A$ by nondecreasing number of ones, breaking ties arbitrarily.
Take the $\lceil a/h\rceil$ occurrences immediately after position $\lfloor a/2\rfloor$ as candidates for the pivot.
Each candidate has at most $a/2$ occurrences after it and at most $\lfloor a/2\rfloor+\lceil a/h\rceil-1\leq(1/2+1/h)a$ before it.

If two words are incomparable, their coordinatewise difference contains both signs, so they contribute at least one sign change.
Hence the number of ordered incomparable pairs in $A$ is at most $\Sigma(A)$.
Averaging over the candidates gives one occurrence $p$ incomparable with at most $\Sigma(A)/\lceil a/h\rceil\leq h\Sigma(A)/a$ occurrences.

Remove the chosen occurrence of $p$ and all occurrences incomparable with it.
Put the remaining occurrences preceding $p$ in $A^-$ and those following $p$ in $A^+$.
Every $x$ in $A^-$ has at most as many ones as $p$ and is comparable with $p$, so $x\leq p$.
Similarly, $x\geq p$ for every $x$ in $A^+$.
The bounds on the two list sizes follow from the position of $p$.
\end{proof}

\paragraph{The recursive construction.}
The following lemma describes a single step of the recursive construction.
Depending on the current instance, we apply one of the two reductions from Section~\ref{sec:compose}.
In either case, the product $dab$ decreases by a constant factor.

\begin{lemma}[One recursive step]\label{lem:round}
Every active admissible instance $(A,B)$ reduces to at most three admissible instances, each with word length $d'$ and list sizes $a',b'$ satisfying $d'a'b'\leq(2/3)dab$.
If the resulting active instances admit representations of sizes $N_1,\ldots,N_k$, then $(A,B)$ admits a representation of size $\sum_{i=1}^k N_i+O(a+b)$.
\end{lemma}

\begin{proof}
Choose a pivot $p$ as in Lemma~\ref{lem:median}.
Let $Z$ be the list of occurrences in $A$ incomparable with $p$, and put $z=\abs{Z}$.

\emph{Splitting by comparison.}
Suppose $2R^2z^2\leq\Sigma(A)$.
Remove the chosen occurrence of $p$ and all occurrences in $Z$ from $A$.
By Lemma~\ref{lem:median}, the remaining occurrences can be partitioned into $A^+$ and $A^-$ satisfying the assumptions of Lemma~\ref{lem:pivot}.
Applying this lemma gives the two main instances
\[
 (\widehat A^+_L,\widehat B_L)
 \qquad\text{and}\qquad
 (\widehat A^-_R,\widehat B_R).
\]
If $Z$ is nonempty, we also construct the additional instance $(Z,B)$ using the original words.

By Lemma~\ref{lem:median} and $h\geq6$, we have $\abs{A^+},\abs{A^-}\leq(1/2+1/h)a\leq2a/3$.
Moreover, since $2R^2z^2\leq\Sigma(A)\leq2a^2$, we have $z\leq a/R\leq a/2$.
Thus every resulting instance satisfies $a'\leq2a/3$, $b'=b$ and $d'\leq d$.

\emph{Splitting by position.}
Suppose $2R^2z^2>\Sigma(A)$.
Apply Lemma~\ref{lem:cut} to the entire instance $(A,B)$ with $q=\lfloor d/2\rfloor$.
This gives the two main instances $(A_L,B_L)$ and $(A_R,B_R)$.
Since~\eqref{eq:shape} implies $d\geq2$, both instances satisfy $d'\leq\lceil d/2\rceil\leq2d/3$, $a'=a$ and $b'=b$.

In both cases, $d'a'b'\leq(2/3)dab$.
The main instances are admissible by the bounds on sign changes in Lemmas~\ref{lem:cut} and~\ref{lem:pivot}.
The additional instance is admissible since $Z$ is a sublist of $A$.

\emph{Recursive calls.}
Before recursing, we exchange the two lists of each main instance.
This ensures that the next pivot is chosen from the words derived from $B$.
This will be important in \Cref{sec:size}, where we will bound the label size.
Since $J(x,y)=J(y,x)$, exchanging the lists simply exchanges the roles of the functions $f_i$ and $g_j$.
This preserves both the representation size and the product $d'a'b'$.
We keep the additional instance $(Z,B)$ in its original order.

We recursively construct representations of the active instances and represent the terminal instances directly.

\emph{Combining the representations.}
By Lemmas~\ref{lem:cut} and~\ref{lem:pivot}, we can combine the representations of the two main instances without introducing additional key--value pairs.
If we split by position, this gives a representation of $(A,B)$.
If we split by comparison, we still need to account for the occurrences in $Z$ and the chosen occurrence of $p$.

If $Z$ is nonempty, replace each key $k$ in the representation obtained from Lemma~\ref{lem:pivot} by $2k$ and each key $k$ in the representation of $(Z,B)$ by $2k+1$.
For each occurrence in $B$, take the union of its two sets of key--value pairs.
Thus~\eqref{eq:rep} considers only even keys for occurrences in $A^+$ and $A^-$ and only odd keys for occurrences in $Z$.

Finally, choose an unused key $\kappa$.
Assign $(\kappa,0)$ to the chosen occurrence of $p$ and add $(\kappa,J(p,y))$ to every occurrence $y$ in $B$.
This introduces exactly $b+1$ additional key--value pairs.

Each terminal instance contains at most $a+b$ occurrences and therefore admits a representation of size $O(a+b)$.
Since there are at most three such instances, the resulting representation of $(A,B)$ has size $\sum_{i=1}^k N_i+O(a+b)$.
\end{proof}

\paragraph{Depth of the recursion.}
The original instance is the root of the recursion tree.
The instances produced in one step are the children of the current instance.
By Lemma~\ref{lem:round}, every instance at depth $t$ satisfies $dab\leq(2/3)^t d_0m^2$.
Since $(2/3)^h d_0m^2<1$ and every active instance has $dab\geq1$, no instance at depth $h$ is active.

\paragraph{Depth of the recursion.}
Initially, both lists contain $m$ words of length $d$, so the product of the word length and the two list sizes is $dm^2$.
By Lemma~\ref{lem:round}, this product decreases by a factor of at least $3/2$ in each recursive step.
Consequently, every instance at depth $t$ satisfies
\[
 d'a'b'\leq (2/3)^t dm^2.
\]
Since $(2/3)^h dm^2<1$ and every active instance satisfies $d'a'b'\geq1$, no instance at depth $h$ is active.

\subsection{Bounding the total size}\label{sec:size}

Let $T_0$ denote the original instance consisting of two lists of $m$ words of length $d$.
For any instance $T$ encountered during the recursion, let $a_T$ and $b_T$ denote the sizes of its two lists.

By Lemma~\ref{lem:round}, each active instance $T$ introduces $O(a_T+b_T)$ additional key--value pairs.
It therefore suffices to bound the sum of $a_T+b_T$ over all active instances.
To this end, we use a potential function satisfying the following lemma.

\begin{lemma}\label{lem:potential}
There exists a nonnegative potential function $\Phi$ satisfying the following properties.
\begin{enumerate}
\renewcommand{\labelenumi}{\textup{(\roman{enumi})}}
    \item $\Phi(T_0)=O(m\sqrt{d}\,h^8)$.
    \item For every active instance $T$, we have $a_T+b_T\leq\Phi(T)$.
    \item Let $T_1,\ldots,T_k$ be the active instances obtained by applying Lemma~\ref{lem:round} to an active instance $T$.
    Then $\sum_{i=1}^k\Phi(T_i)\leq(1+2/h)\Phi(T)$.
\end{enumerate}
\end{lemma}

\begin{proof}[Proof of Proposition~\ref{prop:total} assuming Lemma~\ref{lem:potential}]
If $T_0$ is terminal, it admits a representation of size $O(m)$.
Otherwise, let $\mathcal T_t$ denote the collection of active instances at depth $t$ in the recursion tree.

By property~\textup{(iii)}, the sum of the potentials at depth $t+1$ satisfies
\[
 \sum_{T\in\mathcal T_{t+1}}\Phi(T)
 \leq (1+2/h)\sum_{T\in\mathcal T_t}\Phi(T).
\]
Since $\mathcal T_0=\{T_0\}$, induction on $t$ gives
\[
 \sum_{T\in\mathcal T_t}\Phi(T)
 \leq (1+2/h)^t\Phi(T_0).
\]
For $t<h$, we have $(1+2/h)^t\leq e^2$.
Hence properties~\textup{(i)} and~\textup{(ii)} imply
\[
 \sum_{T\in\mathcal T_t}(a_T+b_T)
 \leq \sum_{T\in\mathcal T_t}\Phi(T)
 \leq e^2\Phi(T_0)
 =O(m\sqrt{d}\,h^8).
\]

By Lemma~\ref{lem:round}, the active instances at each depth therefore introduce $O(m\sqrt{d}\,h^8)$ additional key--value pairs.
Since there are at most $h$ depths containing active instances, the resulting representation has size
\[
 O(m\sqrt{d}\,h^9)=O(m\sqrt{d}\log^9(2dm)),
\]
where the equality follows from $h=O(\log(2dm))$.
\end{proof}

\paragraph{Constructing the potential.}
It remains to prove Lemma~\ref{lem:potential}.
Set $R=h^6$ and $C=3h^3R^2$.
For an instance $T=(A,B)$, let $d_T$ denote its word length and define
\[
 P_T=a_T^2+C\Sigma(A)
 \qquad\text{and}\qquad
 Q_T=2b_T^2+C\Sigma(B).
\]
We define the potential of $T$ as
\begin{equation}\label{eq:potential}
 \Phi(T)=\sqrt{d_T}\left(P_T^{5/12}Q_T^{1/12}+P_T^{1/12}Q_T^{5/12}\right).
\end{equation}
The first term will bound $a_T$ and the second will bound $b_T$.
The reason both terms depend on $P_T$ is that when we construct the additional instance $(Z,B)$, only the first list changes.
We need both terms of the potential to decrease in this case.

\begin{proof}[Proof of property (i)]
Recall that $a_{T_0}=b_{T_0}=m$ and $d_{T_0}=d$.
Since both lists are admissible, each of their $m^2$ ordered pairs of occurrences contributes at most two sign changes.
Hence $P_{T_0},Q_{T_0}\leq(2+2C)m^2\leq4Cm^2$.
Substituting into~\eqref{eq:potential} gives
\[
 \Phi(T_0)\leq2\sqrt{d}(4Cm^2)^{5/12+1/12}
 =4m\sqrt{dC}.
\]
Since $C=3h^{15}$, we obtain $\Phi(T_0)=O(m\sqrt{d}\,h^8)$, proving property~\textup{(i)}.
\end{proof}

\begin{proof}[Proof of property (ii)]
Let $T$ be an active instance.
By~\eqref{eq:shape}, we have $a_T\leq d_T^3b_T$.
Multiplying both sides by $a_T^5$ gives $a_T^6\leq d_T^3a_T^5b_T$.
Taking sixth roots and using $a_T^2\leq P_T$ and $b_T^2\leq Q_T$ yields
\[
 a_T\leq\sqrt{d_T}\,a_T^{5/6}b_T^{1/6}
 \leq\sqrt{d_T}\,P_T^{5/12}Q_T^{1/12}.
\]
Similarly, $b_T\leq d_T^3a_T$ gives $b_T\leq\sqrt{d_T}\,P_T^{1/12}Q_T^{5/12}$.
Adding the two inequalities gives $a_T+b_T\leq\Phi(T)$, proving property~\textup{(ii)}.
\end{proof}

To prove property~\textup{(iii)}, we first bound how the quantities $d_T$, $P_T$ and $Q_T$ change when applying Lemma~\ref{lem:round}.

Fix an active instance $T=(A,B)$.
Recall that in Lemma~\ref{lem:round}, we exchange the two lists in each main instance before recursing.
If we split by comparison, the resulting instances are $M_1=(\widehat B_L,\widehat A^+_L)$ and $M_2=(\widehat B_R,\widehat A^-_R)$.
If we split by position, the resulting instances are $M_1=(B_L,A_L)$ and $M_2=(B_R,A_R)$.
In either case, write $M_i=(U_i,V_i)$.
Thus $U_i$ is obtained from $B$ and $V_i$ is obtained from $A$.
Write $d_i,P_i,Q_i$ for the corresponding parameters of $M_i$.
As in Lemma~\ref{lem:round}, let $Z$ denote the list of occurrences in $A$ incomparable with the pivot and put $z=\abs{Z}$.

\begin{lemma}\label{lem:rules}
The main instances satisfy
\[
 \sum_i d_i\leq d_T,\qquad
 \sum_i P_i\leq Q_T,\qquad
 \sum_i Q_i\leq(1+2/h)P_T.
\]
If there is an additional instance $E=(Z,B)$, then $d_E=d_T$, $P_E\leq P_T/R^2$ and $Q_E=Q_T$.
\end{lemma}

\begin{proof}
The first inequality follows immediately from the lengths of the prefixes and suffixes.
By Lemmas~\ref{lem:cut} and~\ref{lem:pivot}, we have $\Sigma(U_1)+\Sigma(U_2)\leq\Sigma(B)$ and $\Sigma(V_1)+\Sigma(V_2)\leq\Sigma(A)$.
Since $\abs{U_i}=b_T$, we obtain $\sum_i P_i\leq2b_T^2+C\Sigma(B)=Q_T$.
To bound $\sum_i Q_i$, observe that
\[
 \sum_i Q_i\leq2\sum_i\abs{V_i}^2+C\Sigma(A)
 =P_T+2\sum_i\abs{V_i}^2-a_T^2.
\]
It therefore suffices to show that $2\sum_i\abs{V_i}^2-a_T^2\leq(2/h)P_T$.

\emph{Splitting by comparison.}
By Lemma~\ref{lem:median}, we have $\abs{V_i}\leq(1/2+1/h)a_T$ and $\sum_i\abs{V_i}\leq a_T$.
Hence $2\sum_i\abs{V_i}^2\leq(1+2/h)a_T^2$, giving the desired bound since $a_T^2\leq P_T$.

\emph{Splitting by position.}
Here $\abs{V_i}=a_T$, so it suffices to show that $3a_T^2\leq(2/h)P_T$.
Since $\Sigma(A)<2R^2z^2$ and $z\leq h\Sigma(A)/a_T$ by Lemma~\ref{lem:median}, we obtain
\[
 3a_T^2\leq\frac{3h^2\Sigma(A)^2}{z^2}
 <6h^2R^2\Sigma(A)
 =\frac{2}{h}C\Sigma(A)
 \leq\frac{2}{h}P_T.
\]

\emph{The additional instance.}
If $E=(Z,B)$ exists, then $d_E=d_T$ and $Q_E=Q_T$.
Since we split by comparison, $2R^2z^2\leq\Sigma(A)\leq2a_T^2$.
Thus $z^2\leq a_T^2/R^2$ and $\Sigma(Z)\leq2z^2\leq\Sigma(A)/R^2$.
Consequently, $P_E=z^2+C\Sigma(Z)\leq P_T/R^2$.
\end{proof}

\begin{proof}[Bounding the growth of the potential]
We first bound the sum of the potentials of the main instances.
Applying H\"older's inequality with exponents $2,12/5,12$ and using Lemma~\ref{lem:rules} gives
\[
\begin{aligned}
 \sum_i\sqrt{d_i}\,P_i^{5/12}Q_i^{1/12}
 &\leq
 \left(\sum_i d_i\right)^{1/2}
 \left(\sum_i P_i\right)^{5/12}
 \left(\sum_i Q_i\right)^{1/12}\\
 &\leq
 (1+2/h)^{1/12}\sqrt{d_T}\,Q_T^{5/12}P_T^{1/12}.
\end{aligned}
\]
Similarly, exchanging the exponents $5/12$ and $1/12$ gives
\[
 \sum_i\sqrt{d_i}\,P_i^{1/12}Q_i^{5/12}
 \leq(1+2/h)^{5/12}\sqrt{d_T}\,Q_T^{1/12}P_T^{5/12}.
\]
Since both exponents are at most $1/2$, adding the two inequalities gives
\[
 \sum_i\Phi(M_i)
 \leq\sqrt{1+2/h}\,\Phi(T)
 \leq(1+1/h)\Phi(T).
\]

We next bound the potential of the additional instance $E$, if present.
By Lemma~\ref{lem:rules}, we have $d_E=d_T$, $Q_E=Q_T$ and $P_E\leq P_T/R^2$.
Since both terms in~\eqref{eq:potential} contain $P_T$ to a power of at least $1/12$, we obtain
\[
 \Phi(E)\leq(R^{-2})^{1/12}\Phi(T)
 =R^{-1/6}\Phi(T)
 =\frac{1}{h}\Phi(T),
\]
where the last equality follows from our choice of $R=h^6$.

Finally, let $T_1,\ldots,T_k$ denote the active instances obtained from $T$.
Since the potential is nonnegative, omitting terminal instances can only decrease the sum of the potentials.
Consequently,
\[
 \sum_{i=1}^k\Phi(T_i)
 \leq(1+1/h)\Phi(T)+\frac{1}{h}\Phi(T)
 =(1+2/h)\Phi(T).
\]
This proves property~\textup{(iii)} and completes the proof of Lemma~\ref{lem:potential}.
\end{proof}
\section*{Research context}

Stephen Alstrup has worked on graph labelling for three decades.
In 2015, Alstrup, Gavoille, Halvorsen and Petersen~\cite{AGHP} noted the gap between the $\Omega(n^{1/3})$ lower bound and the $O(\sqrt n\log n)$ upper bound for distance labelling in unweighted planar graphs.

Over the past two years, Alstrup has resumed work on distance labelling.
At STOC 2026, he introduced Mads Vestergaard Jensen to the planar distance labelling problem.
In November 2026, we obtained our first proof of an upper bound with exponent $1/3$.

\section*{AI Disclosure}

In the summer of 2026, Alstrup set up an AI-assisted research environment based on his notes on graph labelling.
We used Harmonic's Aristotle and Anthropic's Claude Fable, as well as OpenAI's ChatGPT (including GPT-6 Astra models) and Codex.

Throughout the project, we alternated between working with these tools and discussing the arguments with each other.
We used the tools to develop and analyse the planar distance labelling scheme in Section~\ref{sec:scheme} and the word labelling scheme in Section~\ref{sec:main}.
We also used them to explore alternative proofs, search for counterexamples, check intermediate arguments, and draft and revise the manuscript.

Each author takes full responsibility for the entire paper.

\printbibliography

@inproceedings{AGMW,
  author    = {Abboud, Amir and Gawrychowski, Pawe{\l} and Mozes, Shay and Weimann, Oren},
  title     = {Near-Optimal Compression for the Planar Graph Metric},
  booktitle = {Proceedings of the Twenty-Ninth Annual {ACM--SIAM} Symposium on Discrete Algorithms ({SODA})},
  year      = {2018},
  pages     = {530--549},
  publisher = {Society for Industrial and Applied Mathematics},
  doi       = {10.1137/1.9781611975031.35}
}

@inproceedings{FMW,
  author        = {Fredslund-Hansen, Viktor and Mozes, Shay and Weimann, Oren},
  title         = {A Tight Bound for Facial Distance Patterns in Planar Graphs},
  booktitle     = {Proceedings of the 2027 {SIAM} Symposium on Simplicity in Algorithms ({SOSA})},
  year          = {2027},
  publisher     = {Society for Industrial and Applied Mathematics},
  note          = {To appear},
  eprint        = {2608.07187},
  archivePrefix = {arXiv},
  primaryClass  = {cs.DS}
}

@inproceedings{GPPR,
  author    = {Gavoille, Cyril and Peleg, David and P{\'e}rennes, St{\'e}phane and Raz, Ran},
  title     = {Distance Labeling in Graphs},
  booktitle = {Proceedings of the Twelfth Annual {ACM--SIAM} Symposium on Discrete Algorithms ({SODA})},
  year      = {2001},
  pages     = {210--219},
  publisher = {Society for Industrial and Applied Mathematics},
  url       = {https://dl.acm.org/doi/10.5555/365411.365447}
}

@inproceedings{GU,
  author    = {Gawrychowski, Pawe{\l} and Uzna{\'n}ski, Przemys{\l}aw},
  title     = {Better Distance Labeling for Unweighted Planar Graphs},
  booktitle = {Algorithms and Data Structures -- 17th International Symposium ({WADS})},
  series    = {Lecture Notes in Computer Science},
  volume    = {12808},
  year      = {2021},
  pages     = {428--441},
  publisher = {Springer},
  doi       = {10.1007/978-3-030-83508-8_31}
}

@inproceedings{LP,
  author    = {Li, Jason and Parter, Merav},
  title     = {Planar Diameter via Metric Compression},
  booktitle = {Proceedings of the 51st Annual {ACM SIGACT} Symposium on Theory of Computing ({STOC})},
  year      = {2019},
  pages     = {152--163},
  publisher = {Association for Computing Machinery},
  doi       = {10.1145/3313276.3316358}
}

@article{LT,
  author  = {Lipton, Richard J. and Tarjan, Robert Endre},
  title   = {A Separator Theorem for Planar Graphs},
  journal = {{SIAM} Journal on Applied Mathematics},
  year    = {1979},
  volume  = {36},
  number  = {2},
  pages   = {177--189},
  doi     = {10.1137/0136016}
}

@misc{RW,
  author        = {Rotbart, Noy and Weimann, Oren},
  title         = {{\~O}ptimal Facial Distance Labeling in Planar Graph},
  year          = {2026},
  eprint        = {2611.11479},
  archivePrefix = {arXiv},
  primaryClass  = {cs.DS}
}

@inproceedings{Tho,
  author    = {Thorup, Mikkel},
  title     = {Compact Oracles for Reachability and Approximate Distances in Planar Digraphs},
  booktitle = {Proceedings of the 42nd Annual {IEEE} Symposium on Foundations of Computer Science ({FOCS})},
  year      = {2001},
  pages     = {242--251},
  publisher = {{IEEE} Computer Society},
  doi       = {10.1109/SFCS.2001.959898}
}

@inproceedings{FGNW,
  author    = {Freedman, Ofer and Gawrychowski, Pawe{\l} and Nicholson, Patrick K. and Weimann, Oren},
  title     = {Optimal Distance Labeling Schemes for Trees},
  booktitle = {Proceedings of the {ACM} Symposium on Principles of Distributed Computing ({PODC})},
  year      = {2017},
  pages     = {185--194},
  publisher = {Association for Computing Machinery},
  doi       = {10.1145/3087801.3087804}
}

@inproceedings{AGHP,
  author    = {Alstrup, Stephen and Gavoille, Cyril and Halvorsen, Esben Bistrup and Petersen, Holger},
  title     = {Simpler, Faster and Shorter Labels for Distances in Graphs},
  booktitle = {Proceedings of the Twenty-Seventh Annual {ACM--SIAM} Symposium on Discrete Algorithms ({SODA})},
  year      = {2016},
  pages     = {338--350},
  publisher = {Society for Industrial and Applied Mathematics},
  doi       = {10.1137/1.9781611974331.ch25},
  note      = {First circulated as a preprint in 2015}
}

\end{document}